\documentclass{article}

\usepackage{PRIMEarxiv}

\usepackage[utf8]{inputenc} 
\usepackage[T1]{fontenc}    
\usepackage{hyperref}       
\usepackage{url}            
\usepackage{booktabs}       
\usepackage{amsfonts}       
\usepackage{nicefrac}       
\usepackage{microtype}      
\usepackage{lipsum}
\usepackage{fancyhdr}       
\usepackage{graphicx}       
\graphicspath{{media/}}     

\usepackage{caption}
\usepackage[table]{xcolor}   
\usepackage{tabularx}
\usepackage{multirow}
\usepackage{array}           

\usepackage{pgfplots}
\pgfplotsset{compat=newest}
\usepackage{xcolor}

\usepackage{tikz}

\title{Software Process Meta Models: An Extended Analysis on Relevance and Tool Support
\thanks{\textit{\underline{Citation}}: 
\textbf{Authors. Title. Pages.... DOI:000000/11111.}} 
}

\author{
  Christoph Knieke, Mohammad Abbousch, Oliver Greulich, Andreas Rausch, \\
  Institute for Software and Systems Engineering,\\
  Clausthal University of Technology \\
  Clausthal-Zellerfeld, Germany\\
  \texttt{\{christoph.knieke, mohammad.abbousch, oliver.greulich, andreas.rausch\}@tu-clausthal.de} \\
   \And
  Adina Aniculesei \\
  Department of Computer Science and Engineering \\
  University of Gothenburg and Chalmers University of Technology \\
  Gothenburg, Sweden\\
  \texttt{adinaan@chalmers.se} \\
    \And
  Marco Kuhrmann \\
  Herman Hollerith Center \\
  Reutlingen University \\
  Böblingen, Germany\\
  \texttt{kuhrmann@acm.org} \\
}

\begin{document}
\maketitle

\begin{abstract}
Software process meta models are means to model, organize, and document software and system development processes. However, in the light of recent developments, the evolution of such meta models and if these reflect the changes in the ways software is developed is unclear. This paper presents a combined systematic mapping study and systematic literature review to capture the state-of-the-art in software process meta models and process languages. From 104 publications on the general topic, 53 explicitly deal with software process meta models. The review of these papers reveals that the field of software process meta models has consolidated and that only the SPEM meta model and the German V-Modell XT receive updates and tool support. However, to a large extent, BPMN seems to have replaced the real software process meta models and became the new standard approach for modeling, documenting, and executing processes. The big picture shows numerous proposals how to extend process meta models, yet, evaluation research is missing.
\end{abstract}


%
\section{Introduction}
\label{sec:introduction}
While agile methods like Scrum or Extreme Programming (XP) have impacted the ways modern software is developed, especially in application domains that deal with safety-critical software-intensive systems, software processes look different .Such processes serve different purposes: they support project teams at the lower level in conducting their development activities, they support the management in steering projects (in com-plex supplier networks), and they interface with certification bodies, e.g., for compliance requirements. For this, large-scale processes often come as so-called hybrid development methods \cite{Te21} that usually reflect the complexity of the system under development and thus can grow large. Software and system development processes at the large scale require software process models to organize hundreds or even thousands of process elements required to operate large-scale projects, e.g., in the automotive sector based on ISO 26262 or in the aerospace domain based on ESA’s ECSS standards. To support these kinds of software processes, software process meta models including modeling languages, infrastructures like editors or user-support tools, are used \cite{KFS13}. Several software process meta models have been devised to provide frameworks for organizing large-scale pro-cesses. However, in recent years, software and systems development went through sig-nificant changes, such as the changed modes of work due to the Covid19 pandemic \cite{NBS22}, the emergence of AI \cite{Li20}, or the use of digital twins to optimize processes \cite{Ki25}. Due to new management tools that build on top of Cloud-based services, com-plex software processes and software process lines also have started their transition to the Cloud \cite{Gr24}.

Despite such changes in the development of software, research on software process meta models seemed to have cooled down. It is unclear if and how such meta models have received updates to reflect such changes—an overview of the current state-of-the-art is not available. Our goal is thus to analyze the body of knowledge to capture the current state-of-the-art in software process meta models with a particular focus on practical relevance, tool and enactment support.

We contribute a study that combines elements of a systematic mapping study and a systematic literature review to draw a big picture of the state-of-the-art in software pro-cess meta models. Our work extends a paper published in 2013 \cite{KFS13} that sets the baseline on which our extended analysis is grounded. Based on 104 publications pub-lished between 2013 and 2024, we identified 53 publications that explicitly address software process metamodels. Our findings draw an inconclusive picture as “traditional” meta models, except for SPEM [OM08] and the German V-Modell XT, seem to have lost relevance and are increasingly replaced by BPMN-based process modeling ap-proaches \cite{OM14}. Yet, numerous concepts and proposals are available that still await their evaluation in practice.

The remainder of this article is organized as follows: Section 2 provides some back-ground and summarizes related work. In Section 3, we present the research method, before we present the results of our study in Section 4, which are discussed in Section 5. We conclude the article in Section 6.
%
%
\section{Background and Related Work}
\label{sec:background-related-work}

Modeling comprehensive software processes constitutes a big challenge, notably in regulated domains such as automotive software development, aerospace, or medical devices. Strict rules and structures have to be implemented to ensure compliance with mandatory standards, such as the ISO 26262. To provide a compliant reference model is not an easy task, yet, if done properly offers opportunities to implement a fine-grained control of the software and system development process. In regulated domains, a software process line [Ku16; Ro06] can provide the basic means to design large-scale processes allowing for compliant software processes. Yet, all these concepts require a certain understanding of few basic modeling concepts. A software process is an instance of a software process model. The software process is executed in a project, i.e., a project team follows a certain way of developing a software product. The larger a software process grows, the more process elements are included, which need to be organized in a meaningful way to implement a sustainable management. A software process model is used to provide such an organization of roles, activities, and work products, their relations and their alignment. What kind of process elements can be contained and described in a process model is defined by the software process meta model, which is the language in which a process is described. 

With SPEM \cite{OM08} and ISO 24744 \cite{Jo07}, two international standards have been published. Yet, process meta models also exist in other forms, e.g., the German V-Modell XT is based on a custom, process-line-enabled meta model \cite{Ku16}, and several commercial tools come with own tool-specific metamodels.

Secondary studies on software process meta models were conducted regularly. Zamli [Za01] focuses on process modeling languages for achieving better control of the soft-ware process. Henderson-Sellers and Gonzalez-Perez \cite{HG05} provide a comparison of the four meta models SPEM, OPF, OOSPICE, and LiveNet with a particular focus on their modeling capabilities. In 2013, Kuhrmann et al. \cite{KFS13} conducted the first check of software process meta models focusing on their practical relevance—this particular study also lays the foundation for the study at hand. For ISO 24744 \cite{Jo07}, no major practical implementations could be found. For the German V-Modell XT, an extensive yet local utilization was found \cite{Ku16}. OMG’s SPEM \cite{OM08} builds the third major family with an extensive use in practice and research. The quality of process modeling languages was studied by García-García \cite{GED19} documenting a variety of attributes and selection criteria. Pichler et al. \cite{Pi12} studied process meta models for their expres-siveness and compared imperative and declarative modeling approaches. García-Borgonon et al. \cite{Ga14} studied process modeling languages and found several limitations, e.g., integration of tools or evolution. More specific studies focus on the comparison of UML-based process languages \cite{Be10}, rule-based languages \cite{ZI10}, or specifically on the SPEM meta model \cite{Ru13}. Lu and Sadiq \cite{LS07} provided an analysis of business process modeling in the context of software processes. Also, several studies in relat-ed topics have been conducted. Dahlin \cite{Da20} reviewed maturity models and found a relevance of a comprehensive process management for ensuring process quality. Wortmann et al. \cite{Wo20} studied general modeling approaches for Industry 4.0 systems and focused on the representation of cyber-physical production systems and the use of standards. Kimmel et al. \cite{Ki25} discussed the applicability of digital twins for optimizing software engineering standards to improve software engineers’ work.

Software process meta models have been studied from different angles, yet, a current study checking the state-of-the-art is missing. Especially in the light of the developments in recent years, it remains unclear if newer developments in software process meta mod-els are available that reflect such developments, such as Covid19-related change of work modes, the increasing importance of AI, the opportunities of supporting software processes using digital twins, and the emergence of hybrid development methods that seemingly better address industry needs. This study fills a gap by analyzing the state-of-the-art and critically reviewing the field.

%
%
\section{Research Design}
\label{sec:research-design}

\begin{figure}
    \centering
    \includegraphics[width=1\linewidth]{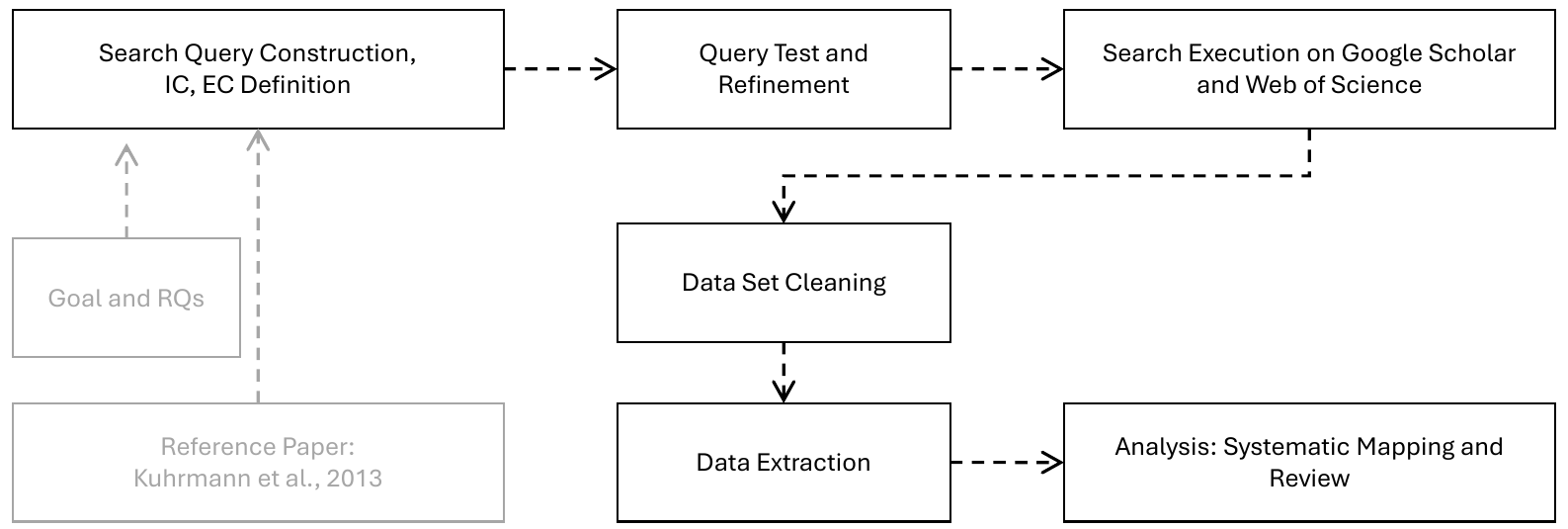}
    \caption{Overview of the research method applied}
    \label{fig:research-method}
\end{figure}

Figure \ref{fig:research-method} illustrates our research approach in which we opted for a secondary study, which is grounded in and extends a previously conducted study \cite{KFS13}. We use ele-ments of a systematic mapping study \cite{PVK15} to explore the field and combine this exploration with a systematic literature review \cite{KBB15} to aggregate evidence.

\subsection{Objective and Research Questions}
\label{subsec:rd-objective-research-questions}

Our main goal is to analyze the body of knowledge to capture the current state-of-the-art in software process meta models with a particular focus on practical relevance, tool and enactment support. For this, we collect information on standardized and proprietary software process meta models. Since software process meta models are around for several years, we ground our research in a previously published study \cite{KFS13} from which we borrow key elements of the research design. To achieve our goal, we pose the following research questions: 

\textbf{RQ1} \textit{Which software process meta models and languages are available?} This research question aims to identify currently available and used software process meta models and languages. Since we ground our study in [KFS13], we reuse the original research design of the literature review, yet modify the data extraction and analysis procedures where necessary, e.g., regarding the extraction of information on enactment capabilities. Eventually, this research question will provide a big picture of available software process meta models.

\textbf{RQ2} \textit{How are the software process meta models and the enactment of their instances supported by tools?} Based on the big picture of software process meta models as found in RQ1, this research question addresses the question for the support process engineers and process users get when grounding their processes in a software process meta model. Specifically, we (i) analyze the tool support at the process engineering level by evaluat-ing the process engineering environment, and (ii) we evaluate if end users are provided with the ability to enact process models in their projects. This research question aims to identify such capabilities and how these are specifically realized.

\subsection{Data Collection}
\label{subsec:rd-data-collection}

In this section, we describe the data collection and study selection procedures.

\textbf{Search Strategy} Since we aim to present an extended view compared to an earlier study \cite{KFS13}, we decided to connect this study with the earlier study and thus adapting the original search strategy: instead of conducting a multi-database search, we opted for the meta-search engines Google Scholar as the primary search engine and the Web of Science as a backup. This decision was grounded in the observation that several process engineering activities have evolved into Cloud-based services, e.g., the cancela-tion of the EPF project in 2018 that was replaced by a commercial IBM Tool (cf. Section \ref{subsec:res-rq2}) and from which we expected some impact on peer-reviewed scientific literature. Hence, we used the meta-search engines to also find literature beyond the standard digital libraries. Accordingly, we used the original search query from \cite{KFS13} and modified it to fit the search interfaces of the meta-search engines. The result is the search query S1 and a set of context selectors $Cx$ (used for the Web of Science backup search) as summarized in Table \ref{tab:search-string}. The Web-of-Science search was capped. Only the top 100 hits have been included for the significant number of multiple occurrences (EC5) in the full list of papers received. The search string was executed on Feb. 18 and Feb. 19, 2024 and yielded 3,001 potential publications (Table \ref{tab:selection-steps}).

\begin{table}[htbp]
  \centering
  \begin{tabular}{p{0.05\textwidth} p{0.85\textwidth}}
    \toprule
    \textbf{Id} & \textbf{Description} \\
    \midrule
    S1 & ((metamodel AND ``software engineering'') OR (metamodel AND ``development process'') OR (metamodel AND ``software development process'')) \\
    \midrule
    C1 & Year filter: 2013--2024 \\
    C2 & Article Type: Research Article, Review Article \\
    C3 & Discipline/Subject: Computer Science \\
    C4 & Published in: Journals, Conferences \\
    \bottomrule
  \end{tabular}
  \caption{Final search string and context selectors/filter variables}
  \label{tab:search-string}
\end{table}

\begin{table}[htbp]
  \centering
  \begin{tabular}{p{0.05\textwidth} p{0.85\textwidth}}
    \toprule
    \textbf{Id} & \textbf{Description} \\
    \midrule
    IC1 & The paper is relevant to the topic of study \\
    IC2 & Keyword list contains: \textit{process meta model}, \textit{process model}, \textit{process language}, \textit{process enactment}, or variants of these \\
    \midrule
    EC1 & The paper's full text is not available for download. \\
    EC2 & The paper is not peer reviewed. \\
    EC3 & The paper is not related to software-producing organizations. \\
    EC4 & The paper is not in English. \\
    EC5 & The paper occurs multiple times in the result set. \\
    EC6 & The paper is a tutorial, workshop, poster, or keynote only. \\
    \bottomrule
  \end{tabular}
  \caption{Inclusion criteria (IC) and exclusion criteria (EC)}
  \label{tab:criteria}
\end{table}

\begin{table}[htbp]
  \centering
  \begin{tabular}{l r p{0.77\textwidth}}
    \toprule
    \textbf{Step} & \textbf{QTY} & \textbf{Description} \\
    \midrule
    Step 1 & 2,994 & Main \textit{Google Scholar} search; Feb. 18+19, 2024 \\
           & 100   & Backup search in the \textit{Web of Science}; Feb. 19, 2024 (capped: 100 top hits) \\
           & 3,094 & Total (before cleaning) \\
           & \textit{3,001} & \textit{Initial result set without duplicates for selection} \\
    \midrule
    Step 2 & 150   & Publications selected for detailed inspection and data extraction (voting procedure) \\
    \midrule
    \textbf{Step 3} & \textbf{104} & Final result set after inspection used for data extraction \\
    \bottomrule
  \end{tabular}
  \caption{Overview of the search results and the selection steps of the publications}
  \label{tab:selection-steps}
\end{table}

\textbf{Study Selection} We defined the inclusion criteria (IC) and exclusion criteria (EC) listed in Table \ref{tab:criteria} to be applied for selecting those studies that qualify for an in-depth investigation, i.e., full-text read, data extraction, and synthesis. Following the procedures defined in \cite{KFD17}, the selection procedure included two researchers individually voting the full list of papers found in Table \ref{tab:selection-steps}, Step 1. Both votes were integrated and checked for agreement. Undecided papers were given to a third researcher, who made the final decision (Table \ref{tab:selection-steps}, Step 2). To be included in the final result set, a paper requires at least two positive votes. In this second step, 150 publications (out of 3,001) were selected for inspection and data extraction. In the third and final step, 46 publications have been excluded, mainly due to availability issues (paywall; EC1), language issues (e.g., English titles and abstracts, but Spanish main body text; EC4), or content mismatch (e.g., keywords and abstracts matched, but content does not; violation of IC1). Eventually, 104 publications have been used for data extraction, which are summarized in Fig. 2.

\subsection{Data Extraction and Analysis}
\label{subsec:rd-data-extraction-analysis}
The resulting 104 publications were analyzed for software process meta models and their abilities. Specifically, the data items shown in Table \ref{tab:extracted-data} were extracted. 

\definecolor{barblue}{RGB}{91,155,213}
\definecolor{trendorange}{RGB}{237,125,49}

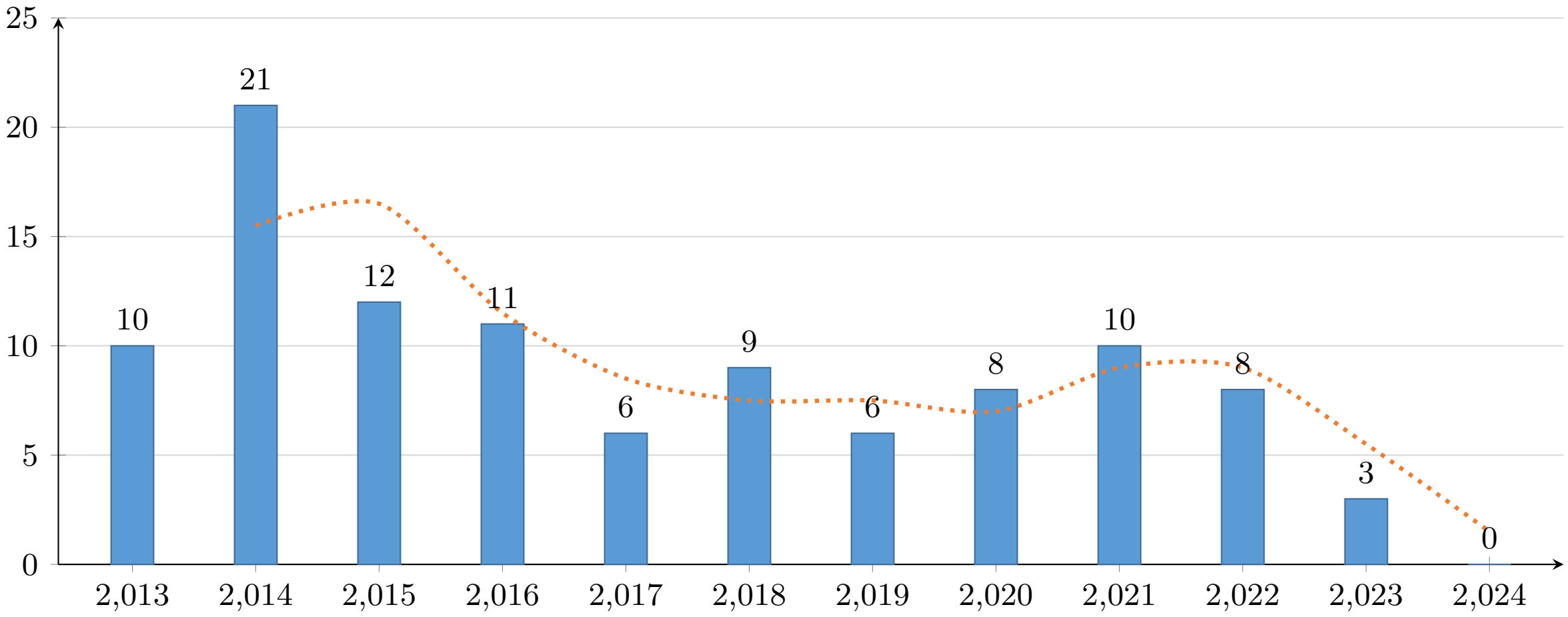
\begin{figure}[htbp]
  \centering
  \begin{tikzpicture}
    \begin{axis}[
      ybar,
      bar width=12pt,
      width=\textwidth,
      height=7cm,
      xmin=2012.4, xmax=2024.6,
      ymin=0, ymax=25,
      xtick={2013,2014,...,2024},
      ytick={0,5,...,25},
      ymajorgrids=true,
      grid style={gray!30},
      tick label style={font=\small},
      axis lines=left,
    ]
      \addplot[
        fill=barblue, draw=barblue!70!black,
        nodes near coords,
        every node near coord/.append style={font=\small, yshift=1pt}
      ]
        coordinates {(2013,10) (2014,21) (2015,12) (2016,11) (2017,6)
                     (2018,9) (2019,6) (2020,8) (2021,10) (2022,8)
                     (2023,3) (2024,0)};

      \addplot[
        smooth, very thick, trendorange, dotted,
        every node near coord/.append style={font=\small, trendorange, yshift=5pt}
      ]
      coordinates {(2014,15.5) (2015,16.5) (2016,11.5) (2017,8.5)
                     (2018,7.5) (2019,7.5) (2020,7) (2021,9)
                     (2022,9) (2023,5.5) (2024,1.5)};
    \end{axis}
  \end{tikzpicture}
  \caption{Publication frequency (n=104, 2013--2024; trend: 2-year floating average)}
  \label{fig:pub-frequency}
\end{figure}

\textbf{Data Extraction} General Data were extracted to implement parts of a Systematic Mapping Study \cite{PVK15} to characterize the result set and to draw a big picture. The study-specific data in the category Process Meta Model and Language Data were used to extract information regarding (software) process meta models and/or process languages for the purpose of identifying means to design enactable processes and to study if there is evidence regarding the practical application of the process meta models. This part of the data extraction also covers the categories Evolution, Guidance, Tools, and Evidence, which we used to connect our findings with the original study \cite{KFS13}. The data extraction was executed in three steps: the first step was executed in the course of conducting the voting (Table \ref{tab:selection-steps}, Step 2) with the focus on the category General Data. The second step of the data extraction happened during the inspection in which study-specific data items were collected during the full-text read that also decided the inclusion in the result set. The third step was executed on the finally selected publications in which missing data items from the previous steps have been completed and further classifications and detailed information have been extracted. This incremental data extraction approach also includes the quality assurance of the extracted data. All data were stored in a spreadsheet for the data analysis.

\textbf{Data Analysis} The data analysis consists of two parts. A quantitative analysis of general and classification data characterizes the result set. For this part, simple tables and charts are used to present data. Regarding the analysis of the contributions, a qualitative analysis of the publications’ content was conducted. The findings are presented visually textually.

\begin{table}[htbp]
  \centering
  \begin{tabular}{p{0.25\textwidth} p{0.7\textwidth}}
    \toprule
    \textbf{Data Item} & \textbf{Description} \\
    \midrule
    \multicolumn{2}{l}{\textit{General Data}} \\
    \midrule
    Research Method & For instance, Design Science, Survey etc.\ to evaluate the context in which a solution was designed/applied \\
    RTF & \textit{Research Type Facet} (RTF; [Wi05]) to evaluate the kind/maturity of the research \\
    Contribution & A classification based on the \textit{Contribution Type Facet} (CTF; [Sh03]) to evaluate the key contribution \\
    \midrule
    \multicolumn{2}{l}{\textit{Process Meta Model and Language Data}} \\
    \midrule
    Contribution Kind & The top-level classification of the actual contribution in the context of this paper: meta model (incl.\ two sub-categories) process, and domain-specific application/example \\
    Language Type & If there are meta models defined, which ones? Are there model ``families''? \\
    Language Version & Analysis of versions of meta models/languages to conclude the (controlled) evolution \\
    Evolution & Analysis of the history of and management of the meta model (based on [KFS13]) \\
    Guidance & Analysis of the support for process engineers regarding design, realization, deployment, and management of software processes, potentially complemented with coaching, training or certification opportunities (based on [KFS13]) \\
    Tools & Analysis of engineering/end-user tools directly included/attached in the meta models or languages (based on [KFS13]) \\
    Evidence & Analysis of practically relevant implementations and/or empirical studies that document the relevance of a specific process meta model (based on [KFS13]) \\
    Enactment & Analysis of the enactment potential of the identified meta models or process languages, i.e., are processes more of a descriptive nature or are they executable? \\
    \bottomrule
  \end{tabular}
  \caption{Overview of the extracted data for data analysis}
  \label{tab:extracted-data}
\end{table}

\subsection{Threats to Validity}
\label{subsec:rd-data-extraction-analysis}

We evaluate the threats to validity according to Wohlin et al. \cite{Wo24}. The internal validity might be affected by the search and selection procedure implemented. To mitigate this threat, we (i) reused a proven search approach from a previously published study \cite{KFS13} and (ii) we applied researcher triangulation for quality assurance. Also note that the limitation to papers available for download could also affect the internal validity, regardless of the implemented mitigation strategies. The construct validity might be affected by an insufficient description of the enactment capabilities in the selected studies. To mitigate this threat, all descriptions have been evaluated and insufficient ones have been excluded from the text-based analysis. The external validity is affected by the set scope, i.e., to assess tools and enactment capabilities for (explicit) software pro-cess meta models only. Publications that were not focused on these have been included to provide context information, yet, our scope is narrowed to a specific use case and, therefore, this scope also affects the conclusion validity. That is, if the use case in the field of process modeling changes, the conclusions drawn from our study might not reflect practice appropriately.

%
%
\section{Results}
\label{sec:results}

After a characterization of the study population, we present the findings structured ac-cording to the research questions presented in Section \ref{subsec:rd-objective-research-questions}.

\subsection{Study Population and Mapping}
\label{subsec:res-study-population-mapping}

In this section, we provide an overview of the studied publications. As shown in Table \ref{tab:selection-steps}, 104 publications have been selected for data extraction. Figure \ref{fig:pub-frequency} shows the publication frequency in the time frame 2013-2024 that shows the interest in software process meta models has a declining trend since 2015. Still, there are a few publications on topics related to process meta models and process languages, however, the trend suggests a saturated research field as the publication frequency drops to single-digit numbers.

\definecolor{hl}{RGB}{68,114,196}

\newcommand{\diaghead}[1]{%
  \multicolumn{1}{c}{%
    \rule{0pt}{3.6cm}%
    \makebox[1.6cm][c]{\raisebox{0.5cm}{\rotatebox[origin=c]{45}{\shortstack{#1}}}}%
  }%
}

\begin{figure}[htbp]
  \centering
  \renewcommand{\arraystretch}{1,2}
  \arrayrulecolor{black} 
  \begin{tabular}{|>{\raggedright\arraybackslash}p{6cm}|*{4}{>{\centering\arraybackslash}p{1.6cm}|}>{\color{gray}}l|>{\color{gray}\itshape\centering\arraybackslash}p{1.2cm}|}
    \multicolumn{1}{l}{} & \diaghead{Evaluation\\Research}
    & \diaghead{Research}
    & \diaghead{Experience\\Paper}
    & \diaghead{Philosophical\\Paper}
    & \multicolumn{1}{c}{} & \multicolumn{1}{c}{} \\
    \hline
    Framework/Method/Technique
      & \cellcolor{hl!12}2 & 0 & 0 & \cellcolor{hl!70}58 & n=60 & \multirow{2}{*}{68} \\
    \cline{1-6}
    Framework/Method/Technique with Tool
      & 0 & 0 & 0 & \cellcolor{hl!25}8 & n=8 & \\
    \hline
    Guideline
      & 0 & 0 & \cellcolor{hl!18}4 & 0 & n=4 & \\
    \hline
    Lessons Learned
      & \cellcolor{hl!12}2 & \cellcolor{hl!12}2 & \cellcolor{hl!12}1 & \cellcolor{hl!12}3 & n=8 & \\
    \hline
    Method/Tool
      & 0 & 0 & 0 & \cellcolor{hl!12}2 & n=2 & \\
    \hline
    Model
      & \cellcolor{hl!12}1 & \cellcolor{hl!12}1 & 0 & \cellcolor{hl!40}14 & n=16 & \multirow{2}{*}{19} \\
    \cline{1-6}
    Model with Tool
      & \cellcolor{hl!12}1 & 0 & 0 & \cellcolor{hl!12}2 & n=3 & \\
    \hline
    Tool
      & \cellcolor{hl!12}1 & 0 & 0 & \cellcolor{hl!12}2 & n=3 & \\
    \hline
    & n=7 & n=3 & n=5 & n=89 & \textbf{104} &  \\
    \hline
  \end{tabular}
  \caption{Categorization of the papers according to RTF and modified CTF (n=104)}
  \label{fig:rtf-ctf}
\end{figure}

\begin{figure}[htbp]
  \centering
  \begin{minipage}[c]{0.45\textwidth}
    \centering
    \includegraphics[width=\linewidth]{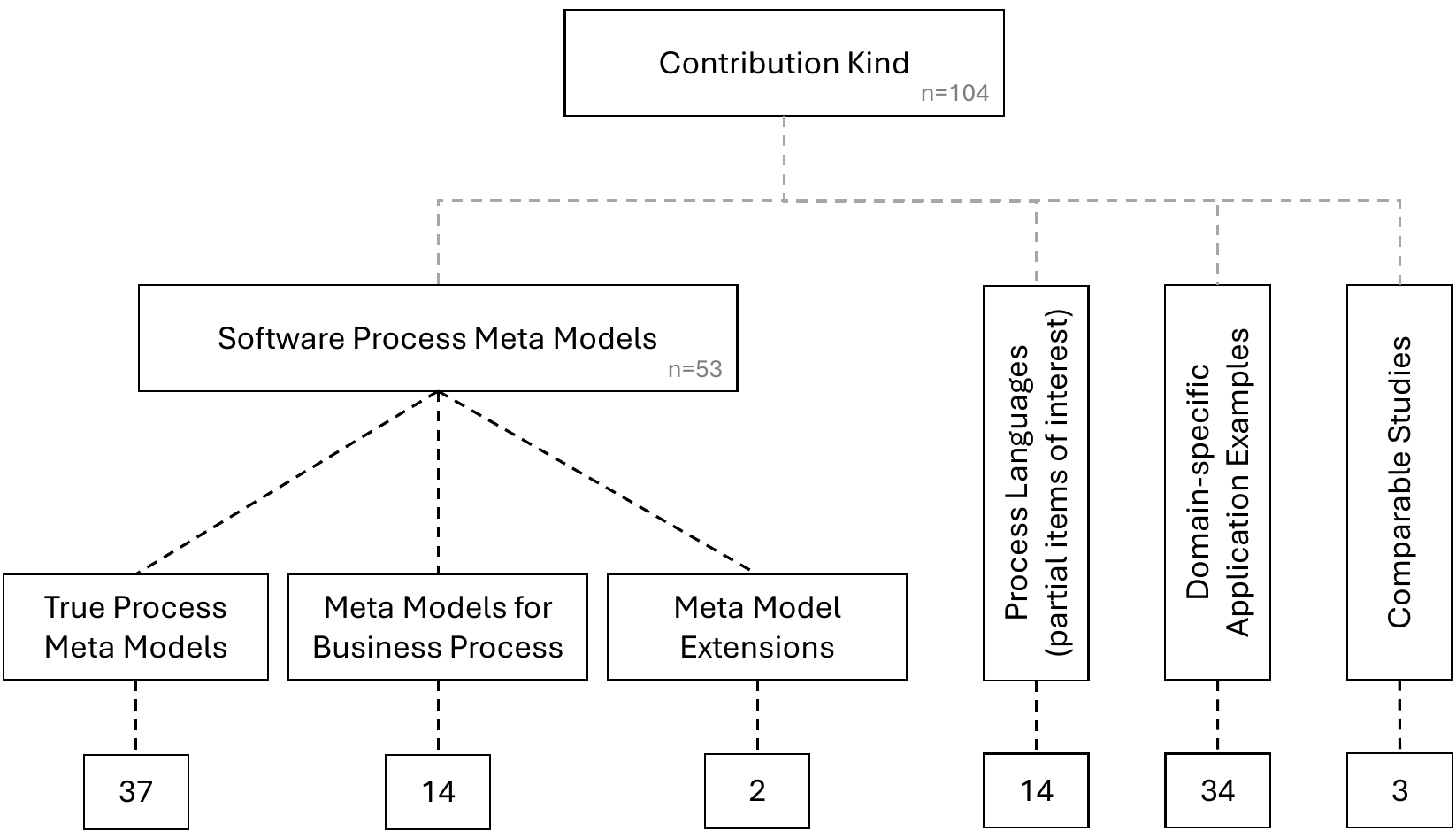}
  \end{minipage}%
  \hfill
  \begin{minipage}[c]{0.45\textwidth}
    \centering
    \includegraphics[width=\linewidth]{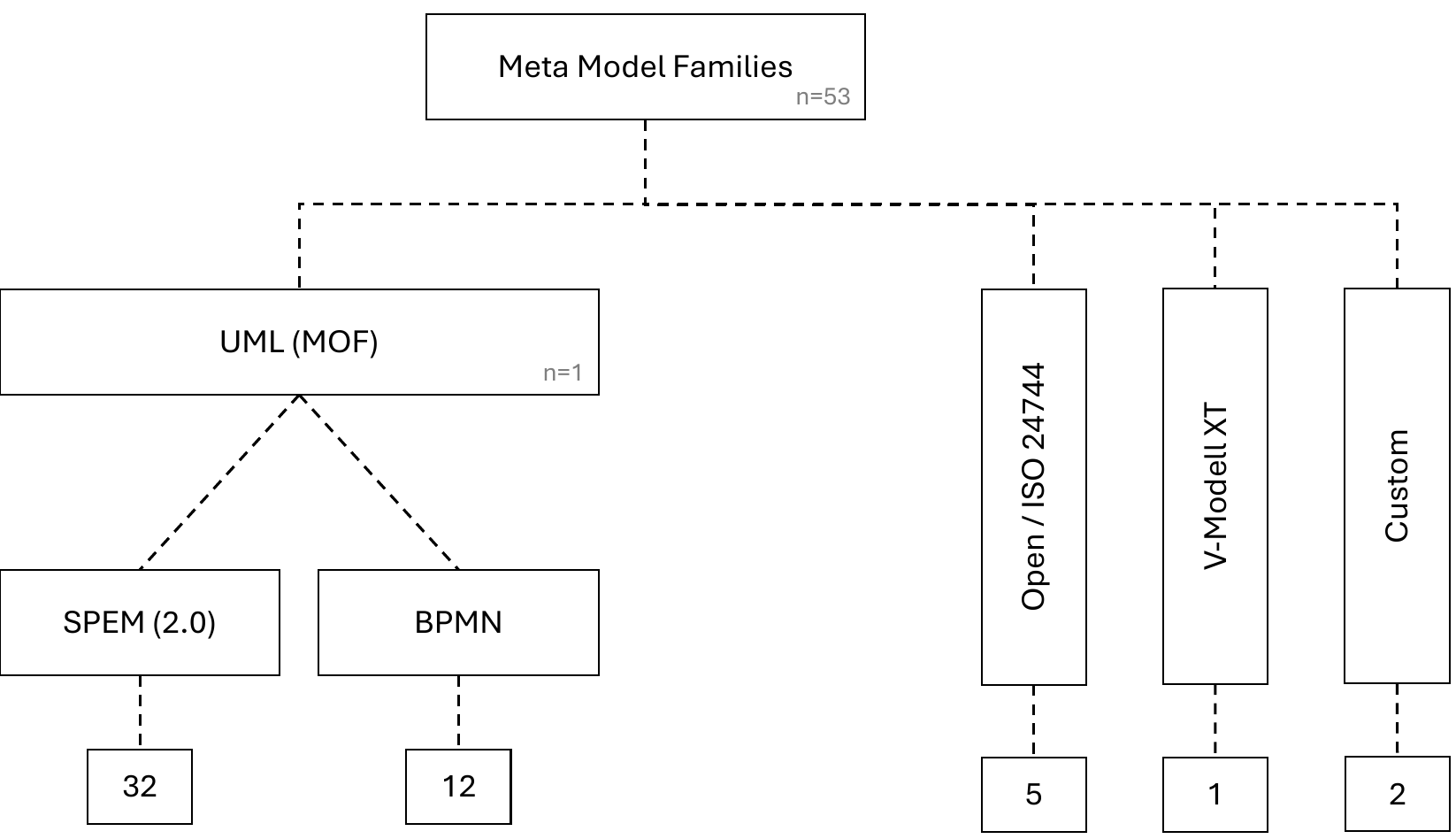}
  \end{minipage}
  \caption{Summary of the key contributions in the context of software process meta models in the result set and refinement of the meta model families found}
  \label{fig:key-contributions}
\end{figure}

To structure the selected publications, we conduct a classification of the papers accord-ing to the research type facet (RTF, \cite{Wi05}) and their key contributions (contribution type facet, CTF, \cite{Sh03}). The result of this categorization is shown in Figure 3. The figure shows that 65.38\% of the papers (in total 68 out of 104) contribute frameworks with/without tool support. Stand-alone models (with/without tool support) account for 18.27\% (19 out of 104). The figure also shows that 85.58\% (89 out of 104) have to be considered solution proposals awaiting their practical evaluation. With only 6.73\% (n=7), evaluation research is lower than to expect when considering the publication frequency (Figure \ref{fig:pub-frequency}).

\subsection{RQ1: Software Process Meta Models and Languages}
\label{subsec:res-rq1}

This section summarizes the findings to answer the first research question (Section \ref{subsec:rd-objective-research-questions}). For this, we initially use the 104 selected papers and classify the key contribution to distinguish actual software process meta models from general processes and domain-specific approaches (Table \ref{tab:extracted-data}).

\newcommand{\full}{\tikz[baseline=-0.5ex]{\fill (0,0) circle (2.2pt);}}
\newcommand{\emptycirc}{\tikz[baseline=-0.5ex]{\draw (0,0) circle (2.2pt);}}
\newcommand{\half}{\tikz[baseline=-0.5ex]{%
  \draw (0,0) circle (2.2pt);%
  \fill (0,-2.2pt) arc (-90:90:2.2pt) -- cycle;}}
\newcommand{\sep}{\,/\,}

\begin{table}[htbp]
  \centering
  \begin{tabular*}{\textwidth}{@{\extracolsep{\fill}} l c c c c}
    \toprule
    \textbf{Criteria} & \shortstack[c]{\textbf{Essence/}\\\textbf{ISO 24744}} & \textbf{SPEM} & \textbf{V-Modell XT} & \textbf{BPMN} \\
    \midrule
    Evolution & \half & \half & \full & \full \\
    Guidance (t/m/s) & \emptycirc\sep\full\sep\full & \full\sep\full\sep\emptycirc & \full\sep\full\sep\full & \full\sep\full\sep\full \\
    Tools & \half & \full & \full & \full \\
    Evidence (a/p/r) & \full\sep\full\sep\emptycirc & \full\sep\full\sep\full & \full\sep\full\sep\full & \full\sep\full\sep\full \\
    \bottomrule
  \end{tabular*}
  \caption{Evaluation of the software process meta models' relevance according to \cite{KFS13}}
  \label{tab:relevance}
\end{table}

\textbf{Key Contributions} A summary of the key contributions in terms of the different software process meta models and languages is provided in Figure 4. Overall, 53 publications directly contribute a meta model. In total, 37 publications focus on a specific “true” process meta model, i.e., a meta model that explicitly targets software development activities, and two more provide extensions to a process meta model. The result set also shows business process modeling languages used for modeling software processes so that we included the 14 publications into this category. Another 51 publications address related topics, e.g., on selected aspects of process languages (n=14) and on numerous domain-specific applications (n=34). These publications have been included in the result to provide extra con-text information if necessary.

\textbf{Meta Model Families} The 53 publications that contribute information about meta models have been refined accordingly. Figure 4 breaks down the publications and shows that two major streams can be found. The first stream includes those meta models that are grounded in the UML—or more specifically, in an UML-based profile (cf. MOF; \cite{OM17}). In this category, we find one publication that directly modifies the UML \cite{Hi14}, 12 publications that use the BPMN \cite{OM14}, and 32 publications that use the SPEM meta model \cite{OM08}. The second stream is characterized by the more custom approaches, whereas two publi-cations go for a custom approach, one publication refers to the V-Modell XT \cite{Ku16}, which is a national standard in Germany, and five publications could be found around the OPEN \cite{FH01, GHY97}, Essence and ISO 24744 \cite{Jo07} standard groups. Compared to the previously conducted study \cite{KFS13} on which this study is based on, the publications show no new major meta model. SPEM, V-Modell XT, and OPEN/ISO 24744 are the three “big ones”, whereas, still, SPEM accounts for the majority of work related to process meta models. However, we could also observe one new competitor: BPMN is increasingly used to model software processes.

\textbf{Relevance of Process Meta Models} To round out the big picture, we use the evaluation schema of the original study \cite{KFS13} and provide an evaluation of the extracted data for the categories Evolution, Guidance, Tools, and Evidence from Table 4. For the evaluation, however, we applied a modification that respects the observed shift in the result set. Particularly, we fused the meta model families OPEN, ISO/IEC 24744, and Essence as they belong to the same family \cite{KFS13}, and OPEN more or less disappeared while Essence can be perceived as the actual implementation of the ISO/IEC 24744. Furthermore, BPMN entered the stage and, thus, we made BPMN an own category. Besides this modification, we kept the original evaluation schema for which the results are summarized in Table \ref{tab:relevance}.

\textit{Evolution} For the meta models, we could observe an evolution, so, the trend found in \cite{KFS13} continues. However, it has to be noted that for the “large” standards ISO/IEC 24744 and SPEM, the evolution has slowed down and/or came to a halt, which lead to a downgrade in the evaluation of the meta model’s evolution. The other meta model families (V-Modell XT, BPMN) are still maintained.

\textit{Guidamce} We distinguish three kinds of guidance and/or support material: technical guidance (t), methodical guidance (m), and supporting material (s). For Essence/ ISO, there is only an inconclusive t-guidance while for the SPEM family, the s-guidance is missing. V-Modell XT and BPMN provide a full support.

\textit{Tools} All evaluated meta model families provide some sort of tool support, which, however, deviates. Since the tool support and the enactment support are the key drivers for this extended study, this evaluation criterion has become a self-contained research question, which is separately handled in Section \ref{subsec:res-rq2}.

\textit{Evidence} The SPEM, V-Modell XT, and BPMN families show a comprehensive evaluation. Especially SPEM served as an experimental platform, e.g., for enactment, so that a consider-able body of knowledge is available. BPMN has become the standard in many areas and, therefore, the body of knowledge is rich. Evidence has been collected in the lab and in the field, e.g., for SPEM, process lines have been studied either in the lab \cite{Lo14} or at the small scale \cite{Al13}, the V-Modell XT has been evaluated for a large-scale software process line in practice \cite{Ku16} and is still in active development \cite{Gr24}.

\subsection{RQ2: Tool Support and Enactment of Process Meta Models}
\label{subsec:res-rq2}

The second research question deals with the availability of tools and the options coming along with the utilization of the process meta models in projects, i.e., software processes being designed using those meta-model-based tools and enacted for particular projects.

\textbf{Tool Support} In general, there was an observable tend in recent years. Formerly fully desktop-based tool infrastructures have been incrementally moved into Cloud environments. Also, certain vendor-specific, proprietary tools, e.g., UL’s Stages process management tool gained more attention. Such a shift could also be observed for the tools found in the original study \cite{KFS13}. For instance, the EPF Composer (Eclipse-based SPEM editor) was canceled and fully replaced by a commercial IBM software. Parts of the V-Modell XT infrastructure moved to the Cloud. In a nutshell, the tool market for software process modeling has dramatically changed and, therefore, we study this evolution in this section.

Table \ref{tab:tools} summarizes the tools for the different process meta modeling activities. Note that for BPMN tools, only the top-10 from a web search have been listed, further information can be taken from various studies such as \cite{NVZ24}. Also, the tools MagicDraw and LucidChart have a special role, since these tools are primarily meant to visualize models via charts. However, for these tools, plug-ins are available that utilize the “drawing” as real models.

Besides the rich market for BPMN tools, tools that are specifically designed to engineer and/or execute software processes are scarcely to find. The most prominent tool, which was also widely used for research on software processes, is the EPF Composer. However, this tool was stopped and the respective Eclipse project was archived when IBM refocused their activities to the commercial IBM Method Composer workbench. That is, currently, there is no free engineering tool for SPEM-based processes available. The web-based Essence Workbench is providing engineering support for the Essence model. Yet, this tool is only available to the public as a Beta version without any support. The V-Model XT has a stable Open Source tool infrastructure that was recently updated with Cloud-based services \cite{Gr24}. Still the engineering framework is available and maintained.

\begin{table}[htbp]
  \centering
  \small
  \begin{tabularx}{\textwidth}{@{}l >{\raggedright\arraybackslash}p{3.8cm} c c X@{}}
    \toprule
    \textbf{Meta Model} & \textbf{Tool} & \textbf{Lic$^{*}$} & \textbf{Avl$^{**}$} & \textbf{Comment} \\
    \midrule
    \multirow{3}{*}{SPEM} & EPF Composer & f & s & Last activity: 2022-07-20, project archived \\
    & IBM Method Composer & c & a & Commercial, cloud-based version of EPF Composer incl.\ integration in IBM's tool infrastructure, uses SPEM2.0 \\
    & Enterprise Architect (MagicDraw) & c & a & Supports SPEM-based process documentation. SPEM 2.0 support (diagrams) \\
    \midrule
    Essence & Essence Workbench & c & a & Mixture of process definition and enactment \\
    \midrule
    \multirow{12}{*}{BPMN} & ArchiMate & f/c & a & Free for non-commercial uses \\
    & Cammunda & f/c & a & Free for non-commercial uses \\
    & BPMN.io & f & a & \\
    & Visual Paradigm & f/c & a & Limited community edition for free; tool: desktop and web \\
    & OpenBPMN & f & a & \\
    & Microsoft Visio & c & a & Modeling, operationalization depends on the available infrastructures and licenses \\
    & Bizagi & c & a & \\
    & SAP Signavio & c & a & \\
    & ARIS & f/c & a & Free for non-commercial uses \\
    & IBM Blueworks Live & c & a & \\
    \cmidrule{2-5}
    & (MagicDraw) & c & a & \multirow{2}{5.5cm}{Primarily for modeling, internal/external plug-ins available} \\
    & (LucidChart) & f/c & a & \\
    \midrule
    \multirow{3}{*}{V-Modell XT} & Standard's tools & f & a & Infrastructure incl.\ editors, configuration tools \\
    & Projektron BCS & c & a & Focused on project management \\
    & in-Step Blue V-Modell XT Edition & c & a & Focused on project management \\
    \bottomrule
  \end{tabularx}
  \caption{Overview of the key tools to support software process meta models (* License: f = free, c = commercial, ** Availability: s = stopped, a = active)}
  \label{tab:tools}
\end{table}

Since the custom approaches do not have reached the broad visibility that the standards have, these tools have been excluded from the in-depth review. Nevertheless, Table \ref{tab:tools} illustrates that there are currently only few tools available for “true” meta-model-based process engineering. A general shift towards BPMN as modeling language, however, is obvious.

\textbf{Enactment}	In total, 37 publications provide statements regarding the enactment of software processes of which 22 can be linked to the meta models identified in Section \ref{subsec:res-rq1}. Due to the particularities of business processes of which is expected that they can be executed to some or to a large degree, in this section, we focus on the enactment capabilities of the “true” process meta models. In this regard, 16 publications describe the enactment of the SPEM meta model, which hardly deviate from the findings of the original study \cite{KFS13}. That is, for the SPEM-based processes, some work has been published on pro-cess enactment, e.g., \cite{AR23, DCB18, Ro18}. However, of all these 16 publications, only one \cite{AR23} was published after 2019 (2013: 3, 2014: 4, 2015: 1, 2016: 2, 2017: 1, 2018: 3, and 2019: 1), which is in line with the archiving of the EPF Composer project. The enactment of the V-Modell XT also slowed down. Enactment, in the current infra-structure, is limited to the capabilities needed to realize software process lines \cite{Ku16} and project tailoring \cite{Gr24}. Tools like in-Step (Table \ref{tab:tools}) can execute V-Modell XT instances.

%
%
\section{Discussion}
\label{sec:discussion}

In this paper, we studied the state-of-the-art of software process meta models with a particular focus on the availability of supporting tools and enactment capabilities. Based on 104 reviewed publications, we identified 53 publications dealing with explicit meta models and another 51 publications that focus on meta-model-related topics that contribute partial aspects of process languages or describe domain-specific applications and/or examples. Applying the evaluation schema of an earlier study \cite{KFS13}, we observed a shift in the field of study, which we explain and discuss in the following.

\textbf{Answering the Research Questions} Our first research question (Section \ref{subsec:rd-objective-research-questions}) aims to explore the software process meta model landscape. For this, we took an earlier study \cite{KFS13} as a baseline. Starting with 2013, we found the majority of the publications (32 out of 53) working on the SPEM meta model, followed by publications on BPMN. The appearance of BPMN is a new trend not observed in the original study. Let alone that the number of publications on software process meta models (Figure 2) drops to low single digits, besides the V-Modell XT, BPMN seems to be the only “active” meta model used for the development of software processes.

Our second research question put emphasis on the capabilities to utilize software pro-cesses. Reviewing the 53 publications on software process meta models, we observed that for BPMN, the tool infrastructure is rich and actively maintained. Narrowing down the scope to “true” software process meta models, we found only one active tool for SPEM (IBM Method Composer). We also found tools for the V-Modell XT (infrastructure), and the V-Modell XT is the only remaining Open Source package. Process enact-ment is mainly present in the context of the BPMN-based processes, while IBM’s tool is integrated with the IBM ecosystem and the V-Modell XT requires third-party tools for enactment.

\textbf{Discussion and Future Work}	Our key findings leave a mixed picture behind. The answers to the research questions created a picture that (i) seems to put BPMN in a key role for process modeling, while (ii) the “true” meta models seem to not attract significant attention anymore. The V-Modell XT seems to be the only process meta model that is still evolving, and only for the V-Modell XT and for SPEM, professional tools are available. The general interest (iii) seems to have dropped. The categorization in Figure \ref{fig:key-contributions} draws an inconclusive picture of this field. In total, 85.58\% of the analyzed publications are classified as \textit{Solution Proposal}, i.e., ideas proposed but (yet) not implemented in practice. 

At the same time the research interest dropped so that there are numerous ideas available with which, actually, nothing happens. Given the recent developments since the original study in 2013, we cannot see any major developments, even though dramatic changes happened. For instance, work modes beyond agile and work from everywhere as a result of the Covid19 pandemic \cite{NBS22} are not reflected. The impact newer developments in the field of ML and AI have on the software process, e.g., \cite{Li20}, are not reflected, too. Finally, new knowledge regarding the actual implementation and application of software processes in industry, e.g., hybrid development approaches \cite{Te21}, are not present even though all these topics pose substantial challenges for the design of software processes. 

The three aspects mentioned above leave an unsorted field behind of which the relevance to practice is high, the relevance to research, however, seems to be not existent anymore. IBM’s withdrawal from the EPF Eclipse project seems to have stopped international research on process meta models. Yet, given the solution proposals and the proven concepts, e.g., enactment, small-scale modeling, and management of software process lines, could also suggest a research field that is settled and that awaits more work in practice to evaluate concepts.

\textit{Future Work} should thus critically investigate the actual needs, i.e., if new modeling concepts are necessary. Also, future work should focus on the evaluation of concepts in practice. Here, the significant appearance of BPMN in the result set needs further investigation. Especially, it should be studied whether this strong appearance is yet another trend that fades out with the emergence of AI-supported processes. Also, all concepts developed so far, should receive a critical review in the light of the recent developments, e.g., new work modes, AI and AI-supported software development, and hybrid models.
%
%
\section{Conclusion}
\label{sec:conclusion}
Based on 104 selected publications, we studied the state-of-the-art in software process meta models. In total, 53 publications addressed process meta models directly. 

The SPEM meta model received the most attention, but research on SPEM faded out, while the BPMN-based processes gained more attention. BPMN seems to have become the new standard for modeling and documenting software processes. For the “true” software process meta models that have been already present in an earlier study, only SPEM and the V-Modell XT have survived and provide tool-support and enactment capabilities. 

However, based on our findings, we conclude that the field of software process meta models seems to have settled. A number of concepts and ideas has been published and awaits their evaluation. However, recent developments regarding, e.g., AI or hybrid models, are not present and the researchers’ interest to integrate these with basic process meta modeling approaches seems to below, while this topic is of huge interest to industry, e.g., AI-supported development processes, notably in regulated domains.

\bibliographystyle{alpha}
\bibliography{references}

@article{Al13,
  author    = {Alegria, J. A. H. and others},
  title     = {{MDE} software process lines in small companies},
  journal   = {Journal of Systems and Software},
  volume    = {86},
  number    = {5},
  pages     = {1153--1171},
  year      = {2013}
}

@article{AR23,
  author    = {Agh, H. and Ramsin, R.},
  title     = {A Model-Driven Approach for Software Process Line Engineering},
  journal   = {Software},
  volume    = {2},
  number    = {1},
  pages     = {21--70},
  year      = {2023}
}

@article{Be10,
  author    = {Bendraou, R. and others},
  title     = {A comparison of six {UML}-based languages for software process modeling},
  journal   = {IEEE Transactions on Software Engineering},
  volume    = {36},
  number    = {5},
  pages     = {662--675},
  year      = {2010}
}

@article{Da20,
  author    = {Dahlin, G.},
  title     = {What can we learn from process maturity models? A literature review of models addressing process maturity},
  journal   = {International Journal of Process Management and Benchmarking},
  volume    = {10},
  number    = {4},
  pages     = {495--519},
  year      = {2020}
}

@inproceedings{DCB18,
  author    = {Diaw, S. and Cisse, M. L. and Bah, A.},
  title     = {An {MDE} Approach for Enactable Software Process Models Generation},
  booktitle = {International Conference on Model-Driven Engineering and Software Development (MODELSWARD)},
  publisher = {SciTePress},
  pages     = {511--518},
  year      = {2018}
}

@book{FH01,
  author    = {Firesmith, D. G. and Henderson-Sellers, B.},
  title     = {The {OPEN} Process Framework: An Introduction},
  publisher = {Addison-Wesley Longman},
  year      = {2001}
}

@article{Ga14,
  author    = {Garc{\'i}a-Borgo{\~n}on, L. and others},
  title     = {Software process modeling languages: A systematic literature review},
  journal   = {Information and Software Technology},
  volume    = {56},
  number    = {2},
  pages     = {103--116},
  year      = {2014}
}

@article{GED19,
  author    = {Garc{\'i}a-Garc{\'i}a, J. A. and Enr{\'i}quez, J. G. and Dom{\'i}nguez-Mayo, F. J.},
  title     = {Characterizing and evaluating the quality of software process modeling language: Comparison of ten representative model-based languages},
  journal   = {Computer Standards \& Interfaces},
  volume    = {63},
  pages     = {52--66},
  year      = {2019}
}

@book{GHY97,
  author    = {Graham, I. and Henderson-Sellers, B. and Younessi, H.},
  title     = {The {OPEN} Process Specification},
  publisher = {Addison-Wesley},
  year      = {1997}
}

@inproceedings{Gr24,
  author    = {Greulich, O. and others},
  title     = {Software Process as a Service: Towards a Software Process Ecosystem},
  editor    = {Richardson, I. and Kl{\"u}nder, J. and Noll, J.},
  booktitle = {Proceedings of the 2024 International Conference on Software and Systems Processes (ICSSP 2024)},
  address   = {Munich, Germany},
  publisher = {ACM},
  month     = sep,
  year      = {2024}
}

@article{HG05,
  author    = {Henderson-Sellers, B. and Gonzalez-Perez, C.},
  title     = {A comparison of four process metamodels and the creation of a new generic standard},
  journal   = {Information and Software Technology},
  volume    = {47},
  number    = {1},
  pages     = {49--65},
  year      = {2005}
}

@inproceedings{Hi14,
  author    = {Hili, N. and others},
  title     = {A model-driven approach for embedded system prototyping and design},
  booktitle = {IEEE International Symposium on Rapid System Prototyping},
  publisher = {IEEE},
  pages     = {23--29},
  year      = {2014}
}

@techreport{Jo07,
  author      = {{Joint Technical Committee ISO/IEC JTC 1, Subcommittee SC 7}},
  title       = {Software Engineering -- Metamodel for Development Methodologies},
  type        = {Technical Report},
  number      = {ISO/IEC 24744:2007},
  institution = {International Organization for Standardization},
  year        = {2007}
}

@book{KBB15,
  author    = {Kitchenham, B. A. and Budgen, D. and Brereton, P.},
  title     = {Evidence-Based Software Engineering and Systematic Reviews},
  publisher = {CRC Press},
  year      = {2015}
}

@inproceedings{KFS13,
  author    = {Kuhrmann, M. and Fern{\'a}ndez, D. M. and Steenweg, R.},
  title     = {Systematic software process development: where do we stand today?},
  booktitle = {International Conference on Software and System Process (ICSSP '13)},
  publisher = {ACM},
  pages     = {166--170},
  year      = {2013}
}

@article{KFD17,
  author    = {Kuhrmann, M. and Fern{\'a}ndez, D. M. and Daneva, M.},
  title     = {On the pragmatic design of literature studies in software engineering: an experience-based guideline},
  journal   = {Empirical Software Engineering},
  volume    = {22},
  number    = {6},
  pages     = {2852--2891},
  publisher = {Springer},
  year      = {2017}
}

@inproceedings{Ki25,
  author    = {Kimmel, R. and others},
  title     = {Digital Twins for Software Engineering Processes},
  booktitle = {2025 IEEE/ACM 47th International Conference on Software Engineering: New Ideas and Emerging Results (ICSE-NIER)},
  pages     = {16--20},
  year      = {2025}
}

@article{Ku16,
  author    = {Kuhrmann, M. and others},
  title     = {Flexible software process lines in practice: A metamodel-based approach to effectively construct and manage families of software process models},
  journal   = {Journal of Systems and Software},
  volume    = {121},
  pages     = {49--71},
  year      = {2016},
  doi       = {10.1016/j.jss.2016.07.031}
}

@inproceedings{Li20,
  author    = {Liu, H. and others},
  title     = {Emerging and Changing Tasks in the Development Process for Machine Learning Systems},
  booktitle = {International Conference on Software and System Processes (ICSSP '20)},
  publisher = {ACM},
  pages     = {125--134},
  year      = {2020}
}

@article{Lo14,
  author    = {Lorenz, W. G. and others},
  title     = {Activity-Based Software Process Lines Tailoring},
  journal   = {International Journal of Software Engineering and Knowledge Engineering},
  volume    = {24},
  number    = {9},
  pages     = {1357},
  year      = {2014}
}

@inproceedings{LS07,
  author    = {Lu, R. and Sadiq, S.},
  title     = {A survey of comparative business process modeling approaches},
  booktitle = {International Conference on Business Information Systems},
  publisher = {Springer},
  pages     = {82--94},
  year      = {2007}
}

@inproceedings{NBS22,
  author    = {Neumann, M. and Bogdanov, Y. and Sager, S.},
  title     = {The COVID-19 Pandemic and its Effects on Agile Software Development},
  booktitle = {International Conference on Software Engineering and Information Management (ICSIM)},
  publisher = {ACM},
  pages     = {51--60},
  year      = {2022}
}

@article{NVZ24,
  author    = {Nikolova, A. and Velinov, A. and Zdravev, Z.},
  title     = {Comparative Analysis of {BPMN} Tools},
  journal   = {Balkan Journal of Applied Mathematics and Informatics},
  volume    = {7},
  number    = {2},
  pages     = {61--70},
  year      = {2024}
}

@techreport{OM08,
  author      = {{Object Management Group}},
  title       = {Software \& Systems Process Engineering Metamodel Specification ({SPEM}), Version 2.0},
  type        = {Technical Report},
  institution = {Object Management Group},
  year        = {2008}
}

@techreport{OM14,
  author      = {{Object Management Group}},
  title       = {Business Process Model and Notation ({BPMN}), v2.0.2},
  type        = {Standard},
  number      = {formal/2013-12-09},
  institution = {Object Management Group},
  year        = {2014}
}

@techreport{OM17,
  author      = {{Object Management Group}},
  title       = {Meta Object Facility ({MOF}) Specification, Version 2.5.1},
  type        = {Technical Report},
  institution = {Object Management Group},
  year        = {2017}
}

@inproceedings{Pi12,
  author    = {Pichler, P. and others},
  title     = {Imperative versus declarative process modeling languages: An empirical investigation},
  booktitle = {Business Process Management Workshops: BPM 2011 International Workshops},
  publisher = {Springer},
  pages     = {383--394},
  year      = {2012}
}

@article{PVK15,
  author    = {Petersen, K. and Vakkalanka, S. and Kuzniarz, L.},
  title     = {Guidelines for conducting systematic mapping studies in software engineering: An update},
  journal   = {Information and Software Technology},
  volume    = {64},
  pages     = {1--18},
  year      = {2015}
}

@article{Ro18,
  author    = {Rochd, A. and others},
  title     = {Synchrostate: A SPEM-based solution for synchronizing activities and products through state transitions},
  journal   = {International Arab Journal of Information Technology},
  volume    = {15},
  number    = {6},
  pages     = {951--961},
  year      = {2018}
}

@article{Ru13,
  author    = {Ruiz-Rube, I. and others},
  title     = {Uses and applications of Software \& Systems Process Engineering Meta-Model process models. A systematic mapping study},
  journal   = {Journal of Software: Evolution and Process},
  volume    = {25},
  number    = {9},
  pages     = {999--1025},
  year      = {2013}
}

@inproceedings{Sh03,
  author    = {Shaw, M.},
  title     = {Writing Good Software Engineering Research Papers},
  booktitle = {International Conference on Software Engineering},
  pages     = {726--736},
  year      = {2003}
}

@article{Te21,
  author    = {Tell, P. and others},
  title     = {Towards the statistical construction of hybrid development methods},
  journal   = {Journal of Software: Evolution and Process},
  volume    = {33},
  number    = {1},
  year      = {2021}
}

@article{Wi05,
  author    = {Wieringa, R. and others},
  title     = {Requirements Engineering Paper Classification and Evaluation Criteria: A Proposal and a Discussion},
  journal   = {Requirements Engineering},
  volume    = {11},
  number    = {1},
  pages     = {102--107},
  year      = {2005}
}

@article{Wo20,
  author    = {Wortmann, A. and others},
  title     = {Modeling languages in Industry 4.0: an extended systematic mapping study},
  journal   = {Software and Systems Modeling},
  volume    = {19},
  pages     = {67--94},
  year      = {2020}
}

@book{Wo24,
  author    = {Wohlin, C. and others},
  title     = {Experimentation in Software Engineering},
  publisher = {Springer},
  year      = {2024}
}

@article{ZI10,
  author    = {zur Muehlen, M. and Indulska, M.},
  title     = {Modeling languages for business processes and business rules: A representational analysis},
  journal   = {Information Systems},
  volume    = {35},
  number    = {4},
  pages     = {379--390},
  year      = {2010}
}

\end{document}